\documentclass[sigconf,nonacm]{acmart}

\usepackage{amsmath,booktabs,pgfplots}
\ifdefined\varnothing\else
  \usepackage{amssymb}
\fi
\pgfplotsset{compat=1.18}

\begin{document}

\title{Exploitation-Aware Statistics Selection for Cardinality Estimation}
\author{Huiju Wang}
\authornote{Huiju Wang and Jiacheng Lou contributed equally to this work.}
\affiliation{%
  \institution{Zhongnan University of Economics and Law}
  \city{Wuhan}
  \country{China}}
\email{wanghj@zuel.edu.cn}

\author{Jiacheng Lou}
\authornotemark[1]
\affiliation{%
  \institution{Zhongnan University of Economics and Law}
  \city{Wuhan}
  \country{China}}
\email{jclou@stu.zuel.edu.cn}

\author{Xiao Yue}
\authornote{Corresponding author.}
\affiliation{%
  \institution{Zhongnan University of Economics and Law}
  \city{Wuhan}
  \country{China}}
\email{yuexiao@zuel.edu.cn}

\author{Yuanfei Sun}
\affiliation{%
  \institution{Zhongnan University of Economics and Law}
  \city{Wuhan}
  \country{China}}
\email{yfsun@stu.zuel.edu.cn}

\begin{abstract}
A statistics advisor chooses which multivariate statistics to
maintain. When statistics overlap, the order in which the estimator
uses them can change cardinality estimates even for a fixed selection.
We study exploitation-aware statistics selection (ESS) when one
unknown priority governs all queries. Global scores a selection
by its worst aggregate loss over shared priorities. PESS relaxes
the shared constraint to obtain an upper bound by summing per-query maxima.
We compare both with advisors that know or control the priority.

We model PostgreSQL 16.14 two-column MCV exploitation by maximal
matchings. In this model, evaluating shared risk is NP-hard even
with two eligible objects per task. Enumerating acyclic conflict
orientations preserves exact risk and speeds up greedy selection
by up to $15.42\times$ over permutation enumeration.
On four AreCEL datasets at two budgets, tuning selection to a
known priority yields lower Test mean absolute log Q-error (MALE)
than Global under that priority in seven comparisons.
Global has both lower mean and lower maximum observed MALE across
orders in those seven. The remaining comparison uses the same set.
PESS yields order-invariant estimates in all eight cases. Its bound is
tight at each selected set, yet penalizes a risk-reducing addition
on every dataset.
\end{abstract}

\maketitle
\pagestyle{plain}

\section{Introduction}
Adding a statistic can make a cardinality estimate worse.
The new object can displace two others that together gave a
better estimate. Across a workload, the same change can help
one query and hurt another. How should a statistics advisor
allocate a maintenance budget when one priority governs all
queries but the advisor cannot predict that priority?

\paragraph{Interference among statistics.}
Consider a query with predicates on $A,B,C,D$. Suppose that
PostgreSQL has two multivariate most-common-value (MCV) objects,
$AB$ and $CD$. In the two-column setting we study, using an
object consumes the predicates on both attributes. The estimator
can use both objects, multiplying their local selectivity estimates
$p_{AB}p_{CD}$. Now add $BC$ (Figure~\ref{fig:shared-path}).
If $BC$ comes first, it blocks both previous objects and the
estimate becomes $p_A p_{BC}p_D$. If either outer pair comes
first, the original product survives. Whenever the new product
is less accurate, adding $BC$ raises the worst-case loss for
this query.

\paragraph{One priority for the workload.}
Two queries can filter the
same attributes with different constants. In Figure~\ref{fig:shared-path},
adding $BC$ raises the worst loss of the second query from zero
to one. Yet the worst total stays at one. Each query incurs its
largest error under a different grouping, and one shared priority
must select the same grouping for both. Summing the individual
maxima would charge twice the attainable loss.

With different eligible pairs, one query's worst outcome may
require $x$ before $y$, another's $y$ before $z$, and a third's
$z$ before $x$. No order meets all three requirements. In our
matching model, maximizing aggregate loss over orders is NP-hard
even for a fixed set with only two eligible objects per query.

\begin{figure}[t]
\centering
\(\mathrm A\mathrel{\overset{AB}{-}}\mathrm B
\mathrel{\overset{BC}{-}}\mathrm C
\mathrel{\overset{CD}{-}}\mathrm D\)
\par\smallskip
\begin{tabular}{@{}lccc@{}}
\toprule
Grouping & Query 1 loss & Query 2 loss & Total \\
\midrule
$AB,CD$ & 1 & 0 & 1 \\
$A,BC,D$ & 0 & 1 & 1 \\
\bottomrule
\end{tabular}
\caption{Adding $BC$ introduces a second grouping. Each row gives
illustrative losses for two equally weighted queries. A shared
priority selects one row for both queries.}
\Description{A four-attribute path. The outer edges and the middle
edge give opposite query losses, each totaling one.}
\label{fig:shared-path}
\end{figure}

\paragraph{Selection precedes deployment.}
An advisor recommends a set~\cite{edbqueryadvisor}.
An administrator who retains existing objects and creates the
rest may deploy it in a different order than one starting from
scratch. PostgreSQL 16.14's \texttt{CREATE STATISTICS} exposes
no priority parameter. Ties on coverage and key count normally
follow catalog OID order~\cite{pg1614source}. Priority can thus
be unknown at selection time and fixed at query time.

On DMV11 we examined all 120 orders of five objects selected
for a reference priority. The first two pair
\texttt{registration\_class} with \texttt{body\_type} and
\texttt{color}, respectively. Swapping them raises mean absolute
log Q-error (MALE) over 10,000 Test queries from 0.47905 to
0.58863 (22.9\%). Across all 24 pairs of orders in which these
objects are adjacent and only their relative order changes,
putting \texttt{color} first raises MALE in every pair.

\paragraph{From estimation to selection.}
Statistics advisors exploit plan sensitivity and the joint value
of statistical views~\cite{chaudhuri2000stats,bruno2002sit,elhelw2009statadvisor}.
Estimators combine local distributions using dependency models
\cite{deshpande2001independence,tzoumas2013graphical} or choose
among inference paths and histograms for each query
\cite{chen2022ceg,huang2026metis}. Metis, for example, resolves
ties among overlapping histograms by construction order.
We study how the priorities a deployment can realize constrain
the value of a proposed set across the workload.

We formulate \emph{exploitation-aware statistics selection} (ESS).
Global evaluates a set by the largest total loss under one shared
order. Only comparisons between conflicting objects affect
exploitation, so Global replays one order per acyclic orientation
of the conflict graph. PESS relaxes the shared-order constraint
and sums the per-query maxima, giving two in Figure~\ref{fig:shared-path}.
This upper bound lets the advisor score queries independently.
We compare both approaches with Nominal, which knows the order,
and Joint-Greedy, which can choose and enforce it.

Our contributions are:
\begin{itemize}
\item We model two-column MCV exploitation by maximal matchings
and give a polynomial test for whether one priority realizes
a prescribed matching for every query.
\item We prove hardness of shared-risk evaluation, bound the gap
between Global and PESS, and characterize when their scores coincide.
\item We give an exact Global scorer parameterized by the number
of conflict pairs. PESS evaluation instead depends on the maximum
number of eligible objects per query.
\item Across four datasets and two budgets, Global lowers the
average of the eight maximum observed Test MALE values
by 10.60\% relative to Nominal. On each dataset, PESS penalizes
an addition that lowers shared risk, even though its bound is
exact at every final PESS selection.
\end{itemize}

\section{Exploitation-aware Statistics Selection}
\label{sec:formulation}

\subsection{Workload, candidates, and budget}
Let $\mathcal I$ be a finite nonempty set of cardinality-estimation
tasks, with positive weights $w_i$, and let $\mathcal E$ be a finite
universe of candidate statistics. The advisor selects one unordered
resource set $M\subseteq\mathcal E$ for the entire workload. Given a
nonnegative resource budget $B$ and positive additive object costs $c_e$,
the feasible family is
\begin{equation}
\mathcal F_B=\{M\subseteq\mathcal E:\sum_{e\in M}c_e\leq B\}.
\label{eq:budget}
\end{equation}
Costs may represent storage bytes or estimated refresh cost times
refresh frequency over a fixed horizon. Shared collection costs can
instead be represented by a set-cost constraint $C(M)\leq B$.
These alternatives change outer feasibility, not fixed-set scheme
analysis. We evaluate the unit-cost case $c_e=1$, i.e., $|M|\leq B$,
consistent with CORDS's top-$k$ recommendation (Section 4.2) and
StatAdvisor's unit-cost option (Section 4.3)
\cite{ilyas2004cords,elhelw2009statadvisor}. Uniform two-column MCV
configurations and a common count constraint avoid additional
cost-aware baseline adaptations. Equal counts do not imply equal
physical costs. Overlapping resources may coexist in $M$; conflicts
constrain exploitation, not installation.

\subsection{Conflict-based statistics exploitation}
For task $i$, let $\mathcal E_i\subseteq\mathcal E$ be the eligible
candidate statistics, and let $C_i$ be a symmetric, irreflexive
conflict relation on $\mathcal E_i$. For a strict total order
$\pi\in\Pi(M)$ on $M$, the estimator scans $M\cap\mathcal E_i$
in priority order, accepting each resource that conflicts with no
accepted predecessor. The accepted set defines the complete scheme
$\gamma_i(M,\pi)$, with uncovered predicates handled by the baseline.
All tasks share $\pi$. Eligibility and conflicts depend only on
the task and candidate identities. The empty set has one order.

Define the admissible marginal scheme family and the joint family
by
\begin{align}
\Gamma_i(M)&=\{\gamma_i(M,\pi):\pi\in\Pi(M)\},\\
\mathcal U(M)&=\{(\gamma_i(M,\pi))_{i\in\mathcal I}:
                       \pi\in\Pi(M)\}.
\end{align}
By construction,
\begin{equation}
\mathcal U(M)\subseteq\prod_{i\in\mathcal I}\Gamma_i(M).
\label{eq:joint-inclusion}
\end{equation}
Individually attainable schemes can require incompatible priorities,
making the inclusion strict. Scheme uncertainty arises when the
deployment priority is unknown or uncontrolled.

Section~\ref{sec:pg-model} instantiates this mechanism for restricted
two-column MCV exploitation in PostgreSQL; the corresponding
scheme family consists of maximal matchings. Physical realizability
of abstract orders depends on the engine.

\subsection{Estimation loss and selection objectives}
Let $N_i\geq0$ be the true cardinality, $T_i=\max\{1,N_i\}$,
and $\widehat N_i(P)>0$ the modeled estimator output for scheme $P$,
including its chosen post-processing. We use absolute log Q-error
\begin{equation}
L_i(P)=|\log\widehat N_i(P)-\log T_i|.
\label{eq:log-loss}
\end{equation}
The framework permits different scheme estimators; the PostgreSQL
surrogate is specified in Section~\ref{sec:pg-model}. Held-out
evaluation uses physical Q-error and its mean absolute log form
(MALE).

For a fixed selected set and priority, define
\begin{equation}
Z(M,\pi)=\sum_{i\in\mathcal I}w_iL_i(\gamma_i(M,\pi)).
\label{eq:aggregate-loss}
\end{equation}

\paragraph{Nominal.}
When a reference exploitation priority is specified, let $\pi_0$
be a strict total order on the entire candidate universe
$\mathcal E$. Nominal targets the resource-selection objective
\begin{align}
F_{\mathrm{Nom}}(M)&=Z(M,\pi_0|_M),\\
\min_{M\in\mathcal F_B}\;&F_{\mathrm{Nom}}(M).
\end{align}
Here $\pi_0|_M$ is the restriction of the reference order to $M$.
The reference is fixed before selection and is independent of
the chronological additions performed by the advisor.

\paragraph{Global (shared-order worst case).}
If a single global priority is shared but its identity is unknown,
the modeled worst aggregate loss is
\begin{equation}
G(M)=\max_{\pi\in\Pi(M)}Z(M,\pi).
\label{eq:global-risk}
\end{equation}
Global targets $\min_{M\in\mathcal F_B}G(M)$. One order must
realize the losses of all tasks simultaneously. The maximizing
order is a witness for the risk of $M$, not a deployment recommendation.

\paragraph{PESS.}
To obtain a task-wise decomposition of the uncertainty model, we
relax the shared-order constraint in
Eq.~\eqref{eq:joint-inclusion} by allowing the full Cartesian
product of marginal scheme families. Under additive workload
aggregation, the resulting pessimistic objective is
\begin{align}
F_{\mathrm{PESS}}(M)
 &=\sum_{i\in\mathcal I}w_i
             \max_{P\in\Gamma_i(M)}L_i(P),\\
\min_{M\in\mathcal F_B}\;&F_{\mathrm{PESS}}(M).
\end{align}
Each task can now be evaluated independently for fixed $M$.
All tasks still share one set and one budget.

\paragraph{Controllable priority.}
If the advisor can enforce any shared order, it can seek a set
minimizing $\min_{\pi\in\Pi(M)}Z(M,\pi)$. Joint-Greedy is a heuristic
for this joint choice. For any fixed feasible $M$,
\begin{equation}
\min_{\pi\in\Pi(M)}Z(M,\pi)\leq F_{\mathrm{Nom}}(M)
\leq G(M)\leq F_{\mathrm{PESS}}(M).
\label{eq:risk-order}
\end{equation}
The reference order is feasible for both extrema. Each task's marginal maximum bounds its loss under
any shared order.

\paragraph{Selection and evaluation.}
These inequalities compare objectives on the same $M$.
Different selections can reverse the ranking. We freeze each selection before
varying its deployment priority. Order invariance means that each
task's estimate is constant across orders. Low worst-case aggregate
loss alone does not imply this property.

\section{Instantiating ESS in PostgreSQL}
\label{sec:pg-model}
We instantiate the general framework using PostgreSQL 16.14
two-column MCVs as a concrete, reproducible setting for structural
analysis, algorithm development and physical evaluation.

\subsection{Restricted mechanism and graph representation}
PostgreSQL 16.14's restriction-selectivity path repeatedly chooses
eligible MCV objects and excludes clauses already estimated.
The chooser ranks eligible objects by newly covered attributes, then by
narrower key count. Remaining ties follow candidate-list order, normally
OID order
\cite{pg1614source}.
\begin{enumerate}
\item A task is an implicitly ANDed conjunction of supported,
non-pseudoconstant MCV-compatible clauses on one base relation. Clauses
are grouped by user attribute; a simple \texttt{BETWEEN} contributes its
two bounds to one group. Disjunctions and expression predicates are
excluded.
\item Candidates are successfully built two-column MCV objects without
expression keys, and both complete endpoint groups are initially
eligible.
\item No other estimator consumes these clauses first; the applicable
candidate list is precisely the installed eligible set, with catalog,
inheritance and privilege conditions satisfied.
\item Each selectable object joins two distinct unestimated groups.
Ranking counts attributes rather than clauses; selecting it consumes
all compatible clauses in both groups.
\end{enumerate}
Thus selecting one object disables every incident object. Represent a
task by an edge-labeled graph $H_i=(V_i,\mathcal E_i)$: vertices are
predicate attributes and each eligible statistic is an edge between its
two keys. Distinct object identities remain distinct even for equal
endpoints. The available graph is $H_i[M]=(V_i,M\cap\mathcal E_i)$;
compatible object sets are matchings. The MCV loop greedily scans edges
in priority order and stops when no disjoint edge remains, so its outcome
is maximal by inclusion. Conversely, placing any maximal matching first
in an abstract order realizes it. Therefore,
\begin{equation}
\Gamma_i(M)=\operatorname{MaximalMatchings}(H_i[M]).
\label{eq:matching-family}
\end{equation}
Maximality refers to inclusion rather than maximum cardinality;
an edgeless graph has only the empty matching. Under the stated
conditions, Eq.~\eqref{eq:matching-family} characterizes scheme
structure. Bounded Train pilots also observed complete clause-group
consumption in BETWEEN cases; calibration of this extension is
discussed in Section~\ref{sec:limitations}.

\paragraph{Probabilistic interpretation.}
A matching $P$ groups predicates by matched pairs and leaves
unmatched attributes as singletons. For a fixed task $i$, let
$p_v$ estimate the selectivity of all predicates on attribute $v$
and let $p_e$ estimate the joint selectivity on the endpoints of
$e$, including the MCV residual correction. Assume that these
local estimates are fixed across configurations and that remaining
predicates receive only single-attribute estimates, with no further
cross-attribute correction. Under independence across groups, the
raw cardinality estimate for a relation of size $|R|$ is
\[
u_i(P)=|R|\prod_{e\in P}p_e
             \prod_{v\in V_i\setminus V(P)}p_v,
\]
where $V(P)$ contains the matched endpoints. For a positive
baseline $u_i(\varnothing)=|R|\prod_{v\in V_i}p_v$, each
$e=\{a,b\}$ replaces $p_a p_b$ by $p_e$. Since matched
pairs are disjoint, these replacements give
\[
\frac{u_i(P)}{u_i(\varnothing)}
 =\prod_{e=\{a,b\}\in P}\frac{p_e}{p_a p_b}
 =\prod_{e\in P}\frac{u_i(\{e\})}{u_i(\varnothing)}.
\]
This identity motivates the singleton What-if corrections below.
The grouping can vary by query, so the construction requires no
common joint distribution across queries.

\subsection{Surrogate estimation and post-processing}
For task $i$, let $n_i^0>0$ be a transformed baseline estimate and
$r_{e,i}>0$ a fixed correction for eligible statistic $e$. For matching
$P$, the raw positive surrogate is
\begin{equation}
\widetilde N_i(P)=n_i^0\prod_{e\in P}r_{e,i},\qquad
x_i(P)=\alpha_i+\sum_{e\in P}b_{e,i},
\label{eq:product}
\end{equation}
where $\alpha_i=\log n_i^0$, $b_{e,i}=\log r_{e,i}$ and
$x_i(P)=\log\widetilde N_i(P)$. Coefficients may have either sign.

\paragraph{Estimator post-processing.}
The function \texttt{clamp\_row\_est} transforms the raw
base-relation estimate~\cite{pg1614source}. For finite nonnegative
inputs $u$, its transformation is
\[
h_{\mathrm{PG}}(u)=
\begin{cases}
1 & u\leq1,\\
10^{100} & u>10^{100},\\
\operatorname{rint}(u)&\text{otherwise}.
\end{cases}
\]
Here \texttt{rint} rounds according to the floating-point rounding
mode (nearest, ties to even under the default mode). The source
also maps NaN and positive infinity to the upper bound; such
raw calibration inputs are rejected in our surrogate. An estimator
surrogate can apply this transformation to the product, rather
than to individual factors. The reported selection experiments use
the continuous lower-clamp approximation $h(u)=\max(1,u)$,
not the full rounded and upper-clamped variant:
\begin{equation}
\widehat N_i(P)=h(\widetilde N_i(P)).
\label{eq:postprocessed-estimate}
\end{equation}
With $t_i=\log T_i$, Eq.~\eqref{eq:log-loss} then becomes
\begin{equation}
L_i(P)=|\max\{0,x_i(P)\}-t_i|.
\label{eq:clamped-model-loss}
\end{equation}

For each Train task, obtain raw pre-clamp base-relation estimates
$u_i(\varnothing)$ and $u_i(\{e\})$ from No-ExtStats and singleton
What-if configurations under the same frozen ordinary statistics and
candidate contents. For the predeclared positive constant $\epsilon$,
let $g_\epsilon(u)=u$ if $u>0$, and $\epsilon$ if $u=0$; negative,
nonfinite and missing values are invalid. Set
\begin{equation}
n_i^0=g_\epsilon(u_i(\varnothing)),\qquad
r_{e,i}=\frac{g_\epsilon(u_i(\{e\}))}{n_i^0}.
\label{eq:coefficient-acquisition}
\end{equation}
Every positive raw estimate, including one below one, is preserved. The surrogate matches transformed baseline and singleton observations
by construction. Multi-edge estimates remain approximations, and zero
replacement can induce large correction factors. The
$1+|\mathcal E_i|$ estimates per task are shared by StatAdvisor-style,
Nominal, Global and PESS across budgets. Train-only diagnostics set
$\epsilon=1$ for the reported selection. Physical Q-error uses
the engine's actual post-processed estimates. Joint realizability
concerns which schemes can occur together. Agreement between the
surrogate and the engine for a given scheme requires separate evidence.

\section{Structural Properties of Scheme Uncertainty}
\label{sec:structure}

Fix $M$ in the matching model and allow every order in $\Pi(M)$.
\subsection{Local feasibility and joint realizability}
Each maximal matching is locally realizable
(Eq.~\eqref{eq:matching-family}). On the path in
Figure~\ref{fig:shared-path}, the middle edge wins exactly when
it comes first. Two tasks with this graph must therefore agree,
although each can individually use either matching.

We next characterize joint realizability for supplied target
matchings, including the case of different task graphs.

\paragraph{Proposition 1 (joint realizability).}
For each task $i$, fix a target matching $S_i\in\Gamma_i(M)$.
For an eligible installed edge $e\notin S_i$, let $A_e$ denote
its two endpoint attributes. Define its target blockers as
\[
D_i(e)=\{f\in S_i:A_e\cap A_f\ne\varnothing\}.
\]
A strict total order $\pi$ on $M$ realizes all the targets
if and only if
\begin{equation}
\forall i,\ \forall e\in(M\cap\mathcal E_i)\setminus S_i,
\quad \exists f\in D_i(e): f\prec_\pi e .
\label{eq:blocker-condition}
\end{equation}

\emph{Proof.}
If greedy returns $S_i$, every eligible edge outside $S_i$
was rejected because it conflicted with an earlier accepted
edge in $S_i$. This proves necessity. For sufficiency,
scan the edges in order and suppose there is a first
decision inconsistent with $S_i$. An edge in $S_i$ cannot
be rejected because previously accepted edges belong to
the same matching and are disjoint from it. An edge outside
$S_i$ cannot be accepted because Eq.~\eqref{eq:blocker-condition}
supplies an earlier target blocker, which has already been
accepted. Both possibilities contradict the first inconsistent
decision. The argument holds for every task under the same
order. \hfill$\square$

\paragraph{Constructive feasibility test.}
Starting with an empty prefix, append any edge $e$ for which
each eligible task either selects $e$ in its target $S_i$ or has
a blocker in $D_i(e)$ already placed. Such an edge can move to
the front of any realizing suffix. Its requirements already hold,
and moving it earlier can only help other edges. Conversely,
the first edge of any realizing suffix must qualify. Thus getting
stuck proves infeasibility, and completion satisfies
Eq.~\eqref{eq:blocker-condition}. After checking target maximality,
each of at most $m=|M|$ rounds scans at most $m$ edges against
input of length $n$, taking $O(m^2n)$ time overall.

\subsection{Hardness of the shared-order worst case}
Evaluating $G(M)$ requires finding a worst jointly realizable tuple.

\paragraph{Proposition 2 (fixed-set hardness).}
Computing $G(M)$ is NP-hard in the freely ordered labeled
matching model with clamp-aware loss~\eqref{eq:clamped-model-loss}, even
when every task has exactly two eligible conflicting edges,
unit task weight, and correction factors in $\{1,2\}$.

\emph{Proof.}
Reduce Maximum Acyclic Subgraph \cite{karp1972reducibility} on a loopless directed graph
$D=(V,A)$. For each vertex $v\in V$, install one labeled
edge $e_v$ in a common star. For each arc $(u,v)\in A$,
create a task with exactly the two eligible edges $e_u,e_v$.
Set its baseline estimate equal to its positive reference
cardinality, its weight to one, and its correction factors
to $r_{e_u,i}=2$ and $r_{e_v,i}=1$. Its two possible
maximal matchings are singletons with losses $\log 2$ and
zero, respectively.

Because all star edges conflict, this task incurs $\log 2$
exactly when $e_u$ precedes $e_v$. Thus
\[
\frac{G(M)}{\log 2}=
\max_{\pi\in\Pi(M)}
\bigl|\{(u,v)\in A:e_u\prec_\pi e_v\}\bigr|.
\]
The right-hand side equals the maximum size of an acyclic
arc subset: forward arcs under any order form an acyclic
subgraph, and any acyclic subgraph admits a topological
order in which all its arcs are forward. The construction
has polynomial size. Since each constructed estimate is either
$T_i$ or $2T_i$ with $T_i\geq1$, the clamp is inactive and
the loss remains zero or $\log 2$, exactly as required by the
reduction. The corresponding restricted threshold
problem with an integer threshold $K$ asks whether at least
$K$ arcs can be forward, and a proposed order can be checked
by integer counting. Therefore the restricted threshold
problem is NP-complete, and computing $G(M)$ is NP-hard.
\hfill$\square$

\paragraph{Corollary (bounded local eligibility).}
Let $d=\max_i |M\cap\mathcal E_i|$ and $t=|\mathcal I|$. Given
the eligible subgraphs, rational weights and rational log inputs
in a common unit, evaluating $F_{\mathrm{PESS}}(M)$ under
Eq.~\eqref{eq:clamped-model-loss} is fixed-parameter tractable in $d$.
Evaluating $G(M)$ remains NP-hard at $d=2$.

\emph{Proof.} For each task, enumerate at most $2^d$ edge subsets.
Mark occupied vertices to check disjointness, then check that each
omitted edge touches a marked vertex. With local vertex indices,
these tests and the loss in Eq.~\eqref{eq:clamped-model-loss} take
$O(1+d)$ operations per subset. Summing the weighted task maxima
takes $O(t(1+d)2^d)$ operations in total, with polynomial bit cost
for rational inputs. In Proposition~2, take unit baseline and truth
and measure logs in units of $\log 2$. Each task has just two
singleton choices, yet their shared order encodes the hard problem.
\hfill$\square$

\paragraph{Lemma (conflict orientations).}
Let $k=|M|$. The conflict graph on $M$ has one edge per
pair sharing an attribute. Write $c$ for its edge count. One topological order per
acyclic orientation suffices to evaluate $G(M)$.

\emph{Proof.} Direct each conflict from earlier to later in a
priority order. The result is acyclic, and every acyclic orientation
arises from any of its topological orders. For each task, an eligible
object is accepted exactly when none of its eligible in-neighbors
is accepted. Induction along the directed graph thus fixes every
task's matching. At most $\min\{k!,2^c\}$ representatives suffice.
Testing all $2^c$ orientations for cycles and replaying each surviving
order in polynomial time gives fixed-parameter tractability in $c$
under the preceding input assumptions. In Proposition~2 the star
induces a clique on objects, so $d=2$ does not bound $c$.
\hfill$\square$

\subsection{The PESS relaxation and its conservatism}

By Eq.~\eqref{eq:joint-inclusion}, replacing the shared-order
joint family by the Cartesian product of the local families
gives
\begin{align}
G(M)&=\max_{\boldsymbol S\in\mathcal U(M)}
              \sum_i w_i L_i(S_i),\\
F_{\mathrm{PESS}}(M)
 &=\max_{\boldsymbol S\in\prod_i\Gamma_i(M)}
              \sum_i w_i L_i(S_i)\\
 &=\sum_i w_i\max_{S_i\in\Gamma_i(M)}L_i(S_i).
\end{align}
The tasks share one selected set $M$, but each task can maximize
its loss independently under PESS.

\paragraph{Proposition 3 (tight task-count bound).}
Let $t=|\mathcal I|\geq1$. For the freely ordered matching
model with nonnegative task losses and positive weights,
\begin{equation}
G(M)\leq F_{\mathrm{PESS}}(M)\leq tG(M).
\label{eq:task-factor}
\end{equation}
The factor $t$ is tight.

\emph{Proof.}
The first inequality follows from Eq.~\eqref{eq:risk-order}.
Let $p_i$ denote task $i$'s weighted worst loss:
\[
p_i=w_i\max_{S\in\Gamma_i(M)}L_i(S).
\]
Local order completeness supplies an order realizing a
maximizing matching for task $i$. Since other losses are nonnegative,
$G(M)\geq p_i$. Summing over the $t$ tasks gives
\begin{equation*}
F_{\mathrm{PESS}}(M)=\sum_i p_i\leq tG(M).
\end{equation*}

For tightness over the unrestricted model family, let $t$
tasks share a star of $t$ eligible installed edges. This
construction requires a budget allowing $t$ objects; tightness
for a fixed smaller budget is not asserted. Set every task weight to one and every
baseline estimate to its positive reference cardinality.
For task $i$, set $r_{e_i,i}=2$ and $r_{e_j,i}=1$ for
$j\ne i$. Every maximal matching is a singleton, and its
estimate is either $T_i$ or $2T_i$. Because $T_i\geq1$, the
clamp is inactive; task $i$ incurs $\log 2$ exactly when
$e_i$ is selected. Consequently $F_{\mathrm{PESS}}(M)=t\log 2$,
while any shared order selects the same first edge for every
task and gives $G(M)=\log 2$. This attains the bound within
the stipulated positive multiplicative model.
\hfill$\square$

\paragraph{Exactness criterion.}
For a fixed $M$, let $A_i$ contain all schemes maximizing $L_i$
over $\Gamma_i(M)$. Then
\[
 F_{\mathrm{PESS}}(M)=G(M)
 \quad\Longleftrightarrow\quad
 \mathcal U(M)\cap\prod_i A_i\ne\varnothing .
\]
\emph{Proof.} A jointly realizable tuple of maximizers attains the
upper bound. Conversely, take an order attaining $G(M)$. Each
task's shortfall from its maximum is nonnegative. At equality, their
positively weighted shortfalls sum to zero; each must vanish.
\hfill$\square$

Proposition~1 tests a given tuple. With ties, one feasible tuple
certifies equality, but failure for one choice of maximizers leaves
other choices open.

\paragraph{Corollary (conflict-free selections).}
If the selected set $M$ contains no pair of conflicting statistics,
then every task's eligible subset has a unique maximal matching: all
eligible edges are mutually disjoint, so the only maximal matching
contains all of them. Hence every priority induces the same scheme and
$F_{\mathrm{Nom}}(M)=G(M)=F_{\mathrm{PESS}}(M)$ for any workload and
losses satisfying the model assumptions.

\paragraph{Implication for resource selection.}
The marginal scheme family need not grow monotonically
with $M$: adding a disjoint eligible edge can invalidate
the completeness of a previously maximal matching.
Adding a conflicting edge can instead introduce another
complete scheme. On the path of Figure~\ref{fig:shared-path},
start with only the two outer edges and assign their unique
complete scheme loss $0.1$. If installing the middle edge
introduces a second complete scheme of loss $2$, the PESS
loss increases to $2$. We therefore treat the budget as an upper
bound and accept only strictly improving additions.

\section{Exploitation-Aware Greedy Selection}
\label{sec:algorithms}
\subsection{Search and reference settings}
Global and PESS use the same add-only search with objective
$F=G$ or $F=F_{\mathrm{PESS}}$. The known-order reference,
Nominal, uses $F=F_{\mathrm{Nom}}$.
Starting at $M=\varnothing$, each round
evaluates every feasible single-object addition and commits the largest
decrease
\begin{equation}
\Delta_F(e\mid M)=F(M)-F(M\cup\{e\})
\label{eq:greedy-gain}
\end{equation}
only for positive gain, breaking ties by stable candidate ID.
If the search stops before exhausting the budget, $M$ is locally
optimal for the Train objective under single-object additions:
$\Delta_F(e\mid M)\leq 0$ for every feasible addition $e$.
For these three methods, insertion order records the search history.

\paragraph{Controllable priority.}
Joint-Greedy builds the deployment order itself. Given prefix
$\pi$ on $M$, it appends the remaining object $e$ minimizing
$Z(M\cup\{e\},\pi\cdot e)$ on Train, with the same tie-break.
We build a full candidate ranking once. Under the unit-cost budget
$B$, we deploy its first $B$ objects in that order, stopping just
before the first non-improving step. Each search optimizes one addition at a time.
\subsection{Global: exact shared-risk scoring}
For each trial set $M$, group tasks by their eligible labeled
edges $E_i^M=M\cap\mathcal E_i$. All tasks in group $g$ select
the same matching under any given order. For each maximal
matching $S$ of that group, cache
$A_g(S)=\sum_{i\in g}w_iL_i(S)$. Global then replays each order once per group.

\begin{center}
\begin{minipage}{\columnwidth}
\hrule\smallskip
\textbf{Algorithm 1. Global risk of a fixed set $M$}\\
\smallskip\hrule\smallskip
\small
Build the conflict graph on $M$ and cache $A_g$ for each $g$.\\
Set $z\gets 0$.\\
\textbf{for each} acyclic orientation $D$ of the graph \textbf{do}\\
\hspace*{1em}Choose a topological order $\pi$ of $D$ and set $v\gets 0$.\\
\hspace*{1em}\textbf{for each} group $g$ \textbf{do}\\
\hspace*{2em}$S\gets$ greedy matching on $g$ in order $\pi$.\\
\hspace*{2em}$v\gets v+A_g(S)$.\\
\hspace*{1em}$z\gets\max\{z,v\}$.\\
\textbf{return} $z$.
\smallskip\hrule
\end{minipage}
\end{center}

We orient conflicts recursively, keeping reachability under the
current partial order. A path between the endpoints forces the
next direction. Otherwise both branches preserve acyclicity.
The conflict-orientation lemma applies the order equivalence
of Macauley and Mortveit~\cite{macauley2009cycle} to each task.
It guarantees that one topological
order per leaf suffices. Maximizing after summation enforces
the same order across groups. For order distributions, each
orientation carries the multiplicity of its linear extensions.

\subsection{PESS: task-wise risk scoring}
PESS uses the same eligible graphs but takes a maximum for
each task before summation. Even tasks with identical eligible
edges may prefer different matchings:

\begin{align}
W_i(M)&=\max_{S\in\Gamma_i(M)}
\left|\max\left\{0,\alpha_i+\sum_{e\in S}b_{e,i}\right\}-t_i\right|,
\label{eq:pess-inner}\\
F_{\mathrm{PESS}}(M)&=\sum_iw_iW_i(M).
\end{align}

In the grouped scorer, we enumerate the maximal matchings of each
eligible graph once. For every matching, we evaluate its loss on
each task in the group and update that task's running maximum.
An empty graph contributes the baseline loss $|\max\{0,\alpha_i\}-t_i|$.
Summing the weighted maxima gives $F_{\mathrm{PESS}}(M)$.

In Figure~\ref{fig:shared-path}, both scorers enumerate two
matchings. Global replays four acyclic orientations representing
the six orders and returns one. PESS takes the maximum down
each query column and returns two.

\section{Experimental Evaluation}
\label{sec:experiments}

We study three questions and an indexed case study.

\begin{itemize}
\item \textbf{RQ1 (Comparative evaluation):} How accurate are the
selected sets under a common reference order, and what accuracy
does Joint-Greedy achieve with its learned order?
\item \textbf{RQ2 (Estimation scheme uncertainty):} How sensitive
are fixed selected statistics sets to changes in exploitation
priority?
\item \textbf{RQ3 (Computation):} What does greedy selection cost,
and how do global conflicts and local eligibility affect scoring?

\end{itemize}
RQ1/RQ2 measure physical estimation quality; RQ3 measures modeled
objective computation. Section~\ref{sec:downstream} separately examines
downstream plan choice and cost.

\subsection{Experimental setup}

We use Census13, Forest10, DMV11, and Power7 from AreCEL~\cite{wang2021arecel}, each with
100,000 official Train and 10,000 official Test occurrences. Selection
uses Train occurrences with unit weights; Test evaluates frozen
selections. For each dataset, the common candidate universe contains
all unordered attribute pairs appearing in Train predicates: 78, 45, 55,
and 21 candidates, respectively. Each candidate is a two-column MCV
object at statistics target 100. The object-count
budget is an upper bound $B\in\{1,\ldots,8\}$; NoExt B0 is the reference,
and ALL is a separate descriptive configuration. The original study
compares CORDS-based and StatAdvisor-style adaptations, Nominal, PESS
and Joint-Greedy. We added Global at B5 and B8 after observing those
results. This supplementary comparison uses frozen Train selections
and the same physical protocol. We count identical deployments once
when reusing observations across methods or budgets.

\paragraph{Baselines.}
CORDS-based ranks candidate pairs by normalized Pearson contingency
score, with NULL as a category, numeric equi-depth buckets and a
frequency-based Other bucket for high-cardinality categorical columns
(cap 32); ties use the original-value distinct-count factor
$D(A)D(B)/D(A,B)$ and stable IDs. Degenerate tables score zero, and
only positive-scoring pairs are selected. This adapts CORDS's correlation-ranking principle to the common MCV
candidate pool.
StatAdvisor-style greedily constructs one positive-benefit group per
Train task using the Nominal local loss, merges identical groups, then
selects the feasible group with greatest fixed aggregate benefit; shared
objects count once. Its group benefits are not recomputed after other
groups are selected. Both baselines are restricted adaptations to the shared candidate
space.

\paragraph{Coefficients and model checks.}
Using a pinned PostgreSQL 16.14 research build and frozen 30,000-tuple
ANALYZE sample per dataset, we
obtain the raw pre-clamp baseline and eligible singleton What-if
estimates for each Train task. Only exact zero is replaced by the
Train-pilot value $\epsilon=1$; positive estimates remain unchanged.
These coefficients are shared across workload-driven methods and
budgets. Train-only checks examine raw zeros, selected multi-edge cases,
clause-group consumption and surrogate correspondence on bounded
pilot inputs. For tasks with no eligible selected statistic, the unique
maximal matching is empty, and its loss is evaluated using the same
clamp-aware formulation in Eq.~\eqref{eq:clamped-model-loss}.

\paragraph{Physical evaluation.}
For each frozen selected set, we create MCV objects at a declared global
priority and verify relative OID order and contents. The canonical
priority is ascending lexicographic order of stable canonical candidate
IDs, restricted to the selected set; reverse and
permuted orders preserve selected definitions, ordinary statistics and
the ANALYZE sample. RQ2 uses the full permutation population for actual
$k\leq5$ and 100 distinct uniform permutations sampled without
replacement for $6\leq k\leq8$. Canonical and reverse are separate
references. We report physical post-clamp base-relation Q-error using the
AreCEL zero convention~\cite{arecelcode} and NumPy linear percentiles; each Test arm has
10,000 occurrences. RQ1/RQ2 use a no-index configuration with sequential scans to
isolate base-relation estimation.

\subsection{How the cardinality floor affects ranking agreement}
On a Census13 Test query with zero true rows, Nominal predicted
one row and StatAdvisor about $9.2\times10^{-32}$ before clamping.
PostgreSQL returned Plan Rows of one for both, giving both a
Q-error of one. The floor captures this tie.

Table~\ref{tab:loss-calibration-ranks} compares rankings by modeled
and physical mean absolute log Q-error (MALE) on frozen selections
from an earlier diagnostic. Each of four datasets and eight budgets
contributes five Train-derived methods and four Test-derived methods
(CORDS uses Train only). Within each origin this gives
$32[\binom{5}{2}+\binom{4}{2}]=512$ pairs overall.
Test-derived selections use the evaluation workload itself.
These diagnostics motivated the floor, making the subsequent Test
evaluation of Train selections retrospective.
\begin{table}[t]
\caption{Pairwise ranking agreement in the frozen diagnostic population.}
\label{tab:loss-calibration-ranks}
\centering\footnotesize
\begin{tabular}{lrrr}
\toprule
Metric pair & Concordant & Inverted & Tied$^\ast$\\
\midrule
Pre-clamp vs physical mean & 262 & 139 & 111\\
Clamp-aware vs physical mean & \textbf{400} & \textbf{1} & 111\\
Pre-clamp vs clamp-aware & 263 & 138 & 111\\
\bottomrule
\end{tabular}
\vspace{1mm}\parbox{\columnwidth}{\footnotesize $^\ast$Tied on either metric; 512 pairs per row.}
\end{table}
Among 401 non-tied comparisons, the floor raises agreement from
65.34\% to 99.75\%. This diagnostic compares methods at a fixed
priority. RQ2 examines how physical error varies with priority.
\subsection{RQ1: Comparative evaluation}
\label{sec:rq1}

\begin{figure*}[t]
\centering
\includegraphics[width=0.94\textwidth]{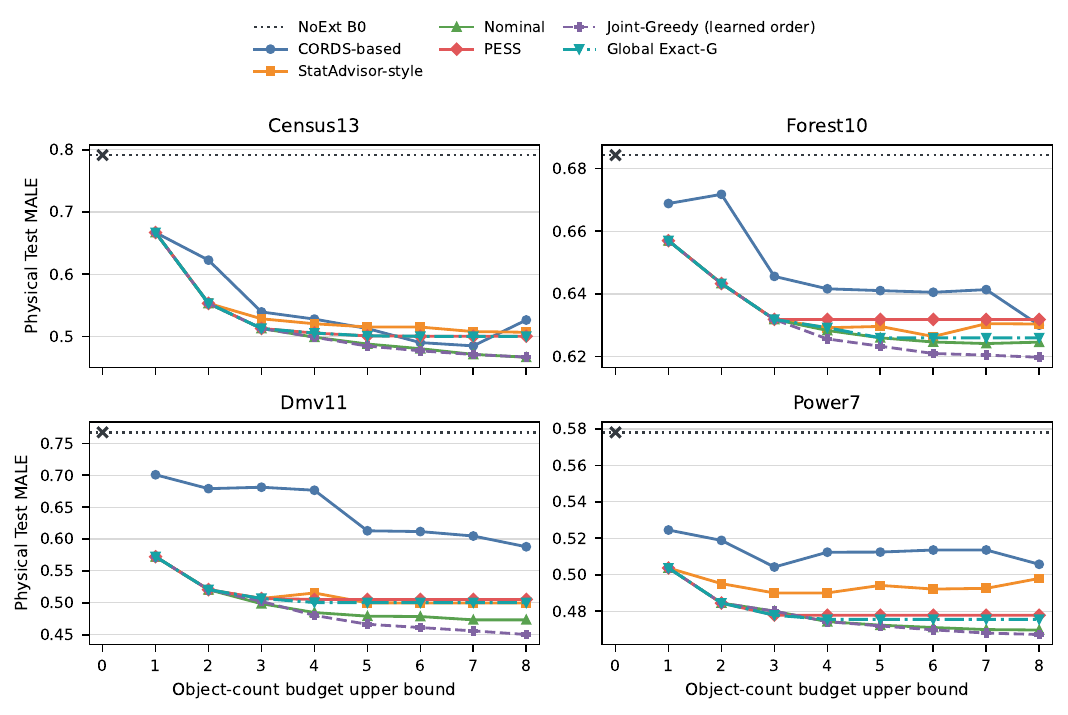}
\caption{Physical Test MALE over frozen B1--B8 object-count budget
upper bounds. NoExt B0 is an order-independent reference. Global Exact-G
uses each frozen greedy-insertion prefix, deployed in canonical priority;
repeated terminal sets remain labeled by their budget upper bound.
Joint-Greedy deploys its learned order. The ALL configuration uses a
different database context.}
\Description{Four panels show physical Test mean absolute log Q-error
from budget one through eight for six selection methods and the
NoExt B0 reference on Census13, Forest10, DMV11 and Power7.}
\label{fig:rq1-budget-curves}
\end{figure*}

How do the selectors compare across budgets? Figure~\ref{fig:rq1-budget-curves}
shows physical Test MALE over B1--B8; Table~\ref{tab:rq1-main} reports
the shared NoExtStats B0 reference and detailed B5/B8 results for each
dataset. Q-error quantiles use the
linear percentile convention and all 10,000 Test occurrences.

Among the three ESS objectives, canonical MALE follows
Nominal $\leq$ Global $\leq$ PESS in all eight B5/B8 comparisons. The two
ties reflect identical sets on Forest10 B5 (Nominal and Global) and
Census13 B5 (Global and PESS).

\begin{table*}[t]
\caption{Physical Test Q-error for the shared NoExtStats B0 reference and
the frozen B5/B8 Train selections. B is an upper object-count budget and
$k$ is the actual selected count. All methods use canonical order
except Joint-Greedy, which deploys its learned order.
Each arm includes all 10,000 Test occurrences; quantiles use NumPy's
linear convention.}
\label{tab:rq1-main}
\centering\scriptsize
\begin{tabular*}{\textwidth}{@{\extracolsep{\fill}}lrrrrrrrrrrrr@{}}
\toprule
 & \multicolumn{6}{c}{Census13} & \multicolumn{6}{c}{Forest10}\\
\cmidrule(lr){2-7}\cmidrule(lr){8-13}
Configuration & $k$ & MALE & P50 & P95 & P99 & Max & $k$ & MALE & P50 & P95 & P99 & Max\\
\midrule
NoExt (B0) & 0 & 0.79139 & 1.40 & 18.50 & 58.00 & 1,638 & 0 & 0.68430 & 1.22 & 17.00 & 69.00 & 9,430\\
CORDS B5 & 5 & 0.51272 & \textbf{1.20} & 7.00 & 24.00 & 1,638 & 5 & 0.64106 & 1.19 & 15.00 & 64.51 & \textbf{9,430}\\
StatAdvisor B5 & 5 & 0.51533 & 1.23 & 7.00 & 22.88 & 1,638 & 5 & 0.62963 & \textbf{1.18} & 15.00 & 64.51 & \textbf{9,430}\\
Nominal B5 & 5 & 0.48785 & \textbf{1.20} & 6.33 & 17.00 & \textbf{103} & 5 & 0.62600 & \textbf{1.18} & 15.00 & 65.00 & \textbf{9,430}\\
Global B5 & 5 & 0.50096 & 1.23 & 6.50 & 16.18 & \textbf{103} & 5 & 0.62600 & \textbf{1.18} & 15.00 & 65.00 & \textbf{9,430}\\
PESS B5 & 5 & 0.50096 & 1.23 & 6.50 & 16.18 & \textbf{103} & 3 & 0.63187 & 1.19 & 15.00 & 64.34 & \textbf{9,430}\\
Joint-Greedy$^\dagger$ B5 & 5 & \textbf{0.48455} & 1.21 & \textbf{6.13} & \textbf{16.00} & \textbf{103} & 5 & \textbf{0.62332} & \textbf{1.18} & \textbf{14.21} & \textbf{64.00} & \textbf{9,430}\\
CORDS B8 & 8 & 0.52644 & 1.20 & 7.83 & 21.58 & 147 & 8 & 0.63004 & \textbf{1.18} & 14.96 & \textbf{64.00} & \textbf{9,430}\\
StatAdvisor B8 & 8 & 0.50677 & 1.23 & 7.00 & 20.67 & 1,649 & 8 & 0.63040 & \textbf{1.18} & 15.00 & \textbf{64.00} & \textbf{9,430}\\
Nominal B8 & 8 & \textbf{0.46660} & \textbf{1.18} & \textbf{6.00} & 16.32 & \textbf{103} & 8 & 0.62462 & \textbf{1.18} & 15.00 & 65.00 & \textbf{9,430}\\
Global B8 & 7 & 0.50016 & 1.23 & 6.49 & 16.29 & \textbf{103} & 5 & 0.62600 & \textbf{1.18} & 15.00 & 65.00 & \textbf{9,430}\\
PESS B8 & 6 & 0.50030 & 1.23 & 6.50 & 16.18 & \textbf{103} & 3 & 0.63187 & 1.19 & 15.00 & 64.34 & \textbf{9,430}\\
Joint-Greedy$^\dagger$ B8 & 8 & 0.46693 & \textbf{1.18} & \textbf{6.00} & \textbf{15.00} & \textbf{103} & 8 & \textbf{0.61979} & \textbf{1.18} & \textbf{14.00} & \textbf{64.00} & \textbf{9,430}\\
\midrule
 & \multicolumn{6}{c}{DMV11} & \multicolumn{6}{c}{Power7}\\
\cmidrule(lr){2-7}\cmidrule(lr){8-13}
Configuration & $k$ & MALE & P50 & P95 & P99 & Max & $k$ & MALE & P50 & P95 & P99 & Max\\
\midrule
NoExt (B0) & 0 & 0.76724 & 1.20 & 86.16 & 3,255.08 & 112,010 & 0 & 0.57814 & 1.07 & 15.00 & 224.00 & 153,909\\
CORDS B5 & 5 & 0.61289 & 1.13 & 46.75 & 1,128.58 & 27,547 & 5 & 0.51241 & \textbf{1.05} & 14.23 & 218.01 & \textbf{153,909}\\
StatAdvisor B5 & 5 & 0.49994 & 1.12 & 27.52 & 463.08 & 13,773.5 & 5 & 0.49412 & 1.06 & 13.83 & 191.04 & 154,248\\
Nominal B5 & 5 & 0.47905 & \textbf{1.11} & 26.92 & 461.02 & \textbf{4,601.5} & 5 & 0.47228 & 1.08 & \textbf{10.02} & \textbf{147.02} & \textbf{153,909}\\
Global B5 & 5 & 0.50034 & 1.12 & 27.52 & 463.08 & 13,773.5 & 4 & 0.47546 & 1.08 & 10.48 & 163.41 & 154,248\\
PESS B5 & 4 & 0.50530 & 1.12 & 27.76 & 584.49 & \textbf{4,601.5} & 3 & 0.47777 & 1.08 & 10.48 & 166.54 & 154,248\\
Joint-Greedy$^\dagger$ B5 & 5 & \textbf{0.46636} & \textbf{1.11} & \textbf{25.42} & \textbf{351.00} & \textbf{4,601.5} & 5 & \textbf{0.47187} & 1.08 & 10.08 & 152.94 & 154,248\\
CORDS B8 & 8 & 0.58787 & 1.13 & 42.01 & 1,003.05 & 14,673 & 8 & 0.50571 & \textbf{1.05} & 13.98 & 191.04 & \textbf{153,909}\\
StatAdvisor B8 & 8 & 0.49968 & 1.12 & 27.50 & 463.08 & 13,773.5 & 8 & 0.49794 & \textbf{1.05} & 14.00 & 195.02 & 154,971\\
Nominal B8 & 8 & 0.47327 & 1.11 & 26.19 & 413.40 & 13,773.5 & 8 & 0.46962 & 1.08 & 10.14 & \textbf{147.02} & 154,248\\
Global B8 & 5 & 0.50034 & 1.12 & 27.52 & 463.08 & 13,773.5 & 4 & 0.47546 & 1.08 & 10.48 & 163.41 & 154,248\\
PESS B8 & 4 & 0.50530 & 1.12 & 27.76 & 584.49 & \textbf{4,601.5} & 3 & 0.47777 & 1.08 & 10.48 & 166.54 & 154,248\\
Joint-Greedy$^\dagger$ B8 & 8 & \textbf{0.45026} & \textbf{1.10} & \textbf{23.39} & \textbf{305.01} & \textbf{4,601.5} & 8 & \textbf{0.46715} & 1.08 & \textbf{10.10} & 150.19 & 154,248\\
\bottomrule
\end{tabular*}
\parbox{\textwidth}{\footnotesize $^\dagger$ Learned order. Bold marks minima within dataset and budget, including ties.}

\end{table*}

At both B5 and B8, Nominal has lower MALE than CORDS-based,
StatAdvisor-style, and PESS on all four datasets. PESS still improves on NoExt B0 in canonical MALE on each dataset. At
B8, Joint-Greedy has the
lowest MALE on Forest10, DMV11, and Power7 and is close to Nominal on
Census13 (0.46693 versus 0.46660); it deploys its learned order, so it
represents a different use case. At B8, PESS stops at $k=6,3,4,3$
on Census13, Forest10, DMV11 and Power7. Global stops at $7,5,5,4$
respectively. Both use the same strict-improvement rule.

\subsection{RQ2: Estimation scheme uncertainty}
\label{sec:rq2}
We vary relative OID order within each selected set. The first
study covers 3,600 configurations (3,338 across CORDS, StatAdvisor,
Nominal and Joint-Greedy, 258 for PESS and four B0 references). The overlapping
Nominal/Global/PESS study covers 1,392 deployments of 16 sets,
including 1,254 reused configurations. Plan Rows vary in 38 of
48 arms across six methods. Plan identity stays fixed within each
set in the three-objective study.

\paragraph{Which sets limit worst-case error?}
Mirroring $G$, we maximize Test MALE over observed orders
within each arm. Global has the lowest average maximum
(0.52627), 10.60\% below Nominal (0.58864). At B5, exhaustive
maxima average 0.52631 and 0.57457, respectively. Global wins
three B5 comparisons and ties on Forest10. At B8 its exhaustive
maxima on Forest10, DMV11 and Power7 beat even Nominal's
sampled maxima (0.50034 vs.\ 0.63751 on DMV11), establishing
six strict improvements overall. On Census13 B8 both maxima
are sampled (0.50058 vs.\ 0.59422). Against PESS, Global has
six lower observed maxima, one tie and one higher maximum
(Census13 B8, where PESS reaches 0.50030).

\paragraph{Set composition at fixed cardinality.}
With five objects each at B5, Global reduces mean Test MALE
over all 120 orders relative to Nominal by 4.55\% on Census13
(0.52483 to 0.50096) and 10.95\% on DMV11 (0.56029 to 0.49896).
On Forest10 both select the same five objects and tie at 0.62632.

\begin{figure*}[t]
\centering
\includegraphics[width=\textwidth]{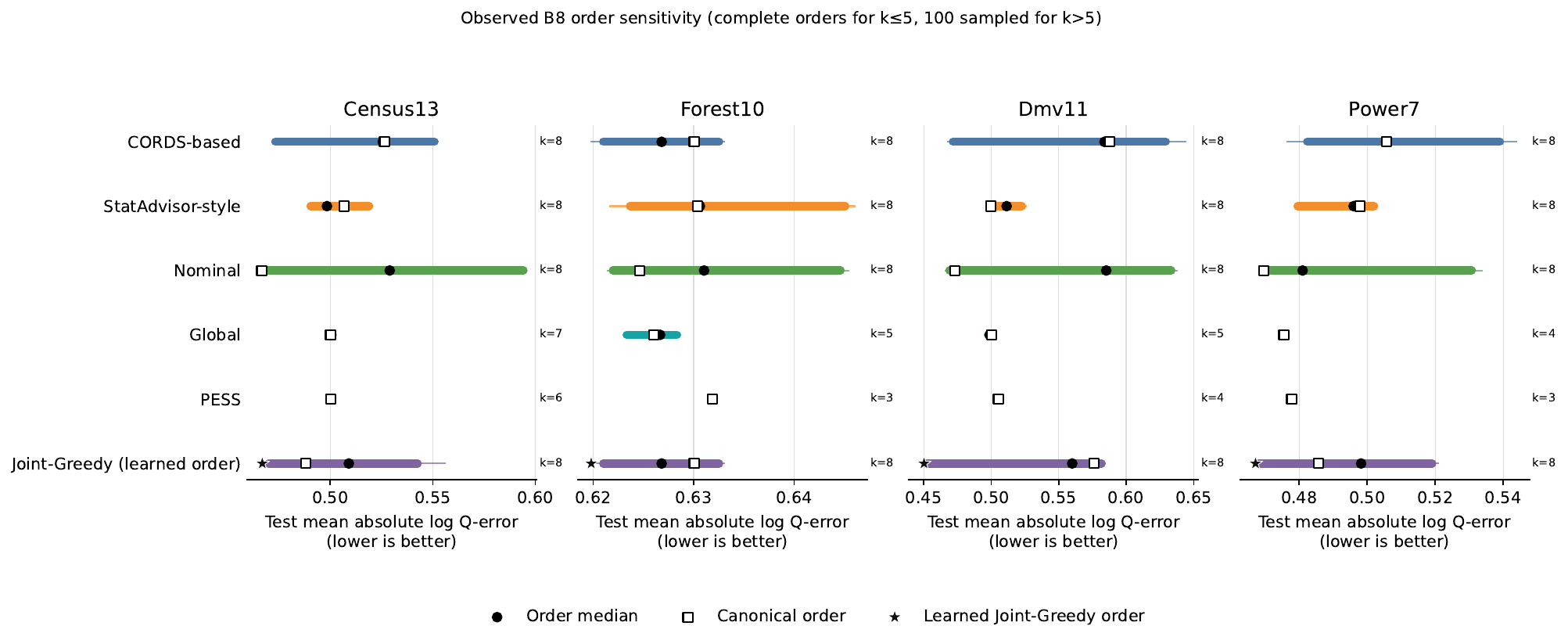}
\caption{Observed B8 deployment-order sensitivity on official Test
occurrences for the original five methods and the supplementary Global B8
selection. The thick interval spans P5--P95, the dot is the order median,
the square marks canonical order, and the star marks Joint-Greedy's learned
order. All permutations were tested for $k\leq5$; larger sets use 100
distinct sampled orders. Whiskers show observed extrema only.}
\Description{Four panels show Test mean absolute log Q-error distributions
over deployment orders for CORDS, StatAdvisor, Nominal, Global, PESS and
Joint-Greedy on Census13, Forest10, DMV11 and Power7. Global is shown only
at B8. Each panel marks observed ranges, fifth-to-ninety-fifth percentile
intervals, medians, canonical orders and the Joint-Greedy learned order.}
\label{fig:rq2-b8-order-spread}
\end{figure*}

\paragraph{Typical orders and individual queries.}
The same seven comparisons favor Global over Nominal on order
means (Table~\ref{tab:rq2-method-summary}). On DMV11 B8, canonical
MALE favors Nominal (0.47327 vs.\ 0.50034), while uniform order
means favor Global (0.49896 vs.\ 0.56050). On Power7 B8, Global's
MALE spans just 0.47546--0.47561 even though 2,368 of 10,000
estimates vary across 24 orders (Figure~\ref{fig:rq2-b8-order-spread}).

\paragraph{Does the relaxation change selection?}
Table~\ref{tab:shared-order-recovery} evaluates the frozen Train
sets under every shared order. All eight PESS sets are conflict-free
and attain their bound. Global yields lower $G$ in seven arms and
ties PESS on Census13 B5. At B8 the relative reduction ranges from
0.008\% on Census13 to 2.006\% on DMV11.

At the first divergence on each dataset, the addition chosen by
Global lowers $G$ but raises $F_{\mathrm{PESS}}$ at the common prefix.
On Power7, after three identical choices, a fourth object reduces
$G$ by 99.418 nats and raises the bound by 6.733. PESS stops, as it
also does at the first divergence on Forest10 (step four) and
Census13 (step seven). On DMV11 both continue at step four.
Global's addition lowers $G$ by 1,171.554 nats, compared with
144.703 for PESS's choice. A bound that is tight at the final set can
still reverse a marginal gain during search.

\begin{table*}[t]
\caption{Exact shared-order analysis on the frozen Train selections.
Losses sum modeled nats over 100,000 occurrences. Counts follow
Nominal/Global/PESS. Gap is $(F_{\mathrm{PESS}}-G)/G$ for Nominal.
For PESS, reference loss and $F_{\mathrm{PESS}}$ equal $G$.}
\label{tab:shared-order-recovery}
\centering\footnotesize
\begin{tabular*}{\textwidth}{@{\extracolsep{\fill}}llcrrrrr@{}}
\toprule
Dataset & $B$ & $k_N/k_G/k_P$ & Nominal ref. & Nominal $G$ & Gap & Global $G$ & PESS $G$\\
\midrule
Census13 & 5 & 5/5/5 & 48,363.702 & 55,024.705 & 2.028\% & 49,743.297 & 49,743.297\\
Census13 & 8 & 8/7/6 & 46,351.425 & 59,942.085 & 5.205\% & 49,676.324 & 49,680.302\\
Forest10 & 5 & 5/5/3 & 60,703.951 & 60,853.209 & 2.561\% & 60,853.209 & 61,219.427\\
Forest10 & 8 & 8/5/3 & 60,584.876 & 62,621.301 & 4.114\% & 60,853.209 & 61,219.427\\
DMV11 & 5 & 5/5/4 & 49,661.061 & 65,463.677 & 4.709\% & 50,926.635 & 51,969.325\\
DMV11 & 8 & 8/5/4 & 48,366.490 & 65,892.398 & 8.039\% & 50,926.635 & 51,969.325\\
Power7 & 5 & 5/4/3 & 46,948.049 & 48,000.811 & 0.784\% & 47,448.611 & 47,548.029\\
Power7 & 8 & 8/4/3 & 46,707.780 & 53,079.873 & 4.243\% & 47,448.611 & 47,548.029\\
\bottomrule
\end{tabular*}
\end{table*}

Table~\ref{tab:rq2-b8-structure} relates Test eligibility to Plan
Rows sensitivity. All PESS sets are conflict-free. On Forest10,
Nominal B5 and Global B5/B8 share a set and canonical MALE
(0.62600) despite different insertion sequences.


\begin{table*}[t]
\caption{B8 structure and sensitivity. Each dataset reports set size
$k$, conflicting pairs $c$, and percentages of 10,000 Test tasks with
no eligible conflicts (Free) or changed Plan Rows versus canonical
under any tested order (Sens.). No plan identity changed.}
\label{tab:rq2-b8-structure}
\centering\scriptsize
\begin{tabular*}{\textwidth}{@{\extracolsep{\fill}}lrrrrrrrrrrrrrrrr@{}}
\toprule
& \multicolumn{4}{c}{Census13} & \multicolumn{4}{c}{Forest10} & \multicolumn{4}{c}{DMV11} & \multicolumn{4}{c}{Power7}\\
\cmidrule(lr){2-5}\cmidrule(lr){6-9}\cmidrule(lr){10-13}\cmidrule(lr){14-17}
Method & $k$ & $c$ & Free & Sens. & $k$ & $c$ & Free & Sens. & $k$ & $c$ & Free & Sens. & $k$ & $c$ & Free & Sens.\\
\midrule
CORDS & 8 & 8 & 53.8 & 25.5 & 8 & 13 & 46.2 & 29.7 & 8 & 18 & 46.3 & 46.7 & 8 & 17 & 43.7 & 49.6\\
StatAdvisor & 8 & 4 & 56.8 & 21.0 & 8 & 14 & 46.2 & 29.9 & 8 & 7 & 47.5 & 44.7 & 8 & 14 & 44.1 & 50.4\\
Nominal & 8 & 5 & 58.3 & 22.0 & 8 & 13 & 45.7 & 30.5 & 8 & 14 & 46.2 & 47.0 & 8 & 13 & 44.5 & 48.2\\
Global & 7 & 1 & 72.7 & 4.9 & 5 & 3 & 60.7 & 20.4 & 5 & 1 & 72.9 & 22.5 & 4 & 1 & 71.3 & 23.7\\
PESS & 6 & \textbf{0} & \textbf{100.0} & \textbf{0.0} & 3 & \textbf{0} & \textbf{100.0} & \textbf{0.0} & 4 & \textbf{0} & \textbf{100.0} & \textbf{0.0} & 3 & \textbf{0} & \textbf{100.0} & \textbf{0.0}\\
Joint-Greedy & 8 & 9 & 52.2 & 26.7 & 8 & 13 & 46.2 & 29.7 & 8 & 13 & 47.0 & 45.8 & 8 & 12 & 45.1 & 47.9\\
\bottomrule
\end{tabular*}
\end{table*}

In the pre-clamp model, all PESS B8 tasks have zero loss range.
Nominal's P95 within-task ranges reach 3.64, 0.86 and 3.34 on
Census13, Forest10 and DMV11, respectively.

For the controllable setting, we hold each Joint-Greedy set fixed.
Its learned order gives mean MALE 0.50628 across the eight arms,
compared with 0.54733 for the canonical order. This comparison
isolates the effect of deployment order on those sets.

\begin{table*}[t]
\caption{Physical Test MALE across eight B5/B8 arms. Mean max and Peak are the mean and largest of the eight observed
order maxima. All averages weight arms equally. SD is within-arm. P95/P99 average Q-error quantiles over orders.
Order statistics use all permutations for $k\leq5$ and 100 sampled orders otherwise. Bold marks minima.}
\label{tab:rq2-method-summary}
\centering\scriptsize
\begin{tabular}{lrrrrrrr}
\toprule
Method & Canonical & Learned & Order mean & Order SD & Mean max & Peak & Mean P95 / P99\\
\midrule
CORDS-based & 0.56614 & -- & 0.56569 & 0.02757 & 0.60221 & 0.66903 & 19.64 / 313.13\\
StatAdvisor-style & 0.53423 & -- & 0.53486 & 0.00607 & 0.54493 & 0.64600 & 15.56 / 216.37\\
Nominal & \textbf{0.51241} & -- & 0.54975 & 0.02862 & 0.58864 & 0.64544 & 18.14 / 291.77\\
Global & 0.52559 & -- & \textbf{0.52537} & 0.00085 & \textbf{0.52627} & \textbf{0.62834} & \textbf{14.84} / \textbf{176.81}\\
PESS & 0.52889 & -- & 0.52889 & \textbf{0.00000} & 0.52889 & 0.63187 & 14.94 / 207.89\\
Joint-Greedy & 0.54733 & 0.50628 & 0.54037 & 0.02117 & 0.56503 & 0.63301 & 17.17 / 238.31\\
\bottomrule
\end{tabular}
\end{table*}


\subsection{RQ3: Selection cost and conflict structure}
\label{sec:rq3}

\paragraph{Greedy selection cost.}
We replayed B8 search on frozen Train coefficients with a common
grouped scorer, rotating method order across three single-threaded
runs. Table~\ref{tab:matched} includes unsuccessful final rounds
and excludes loading, validation and serialization. All methods
reproduced their frozen B5/B8 selections. Both Global variants
returned identical binary64 scores in all 3,783 paired candidate
trials across repeats. On Census13, orientations reduced order
evaluations per search from 3,289,528 to 1,733 and yielded a
$15.42\times$ speedup. Elsewhere gains were small or absent. PESS finished
fastest on every dataset. Only Nominal exhausted the B8 budget.

On Census13, PESS and orientation-based Global accepted the same
first six objects in the same order. They therefore evaluated
the same extensions in each of rounds 1--7. Summing these round
times per run and taking the median over three runs gives 24.27~s for PESS
and 24.66~s for Global. In round seven, PESS stopped while Global
accepted a seventh object. Global spent another 6.31~s (median)
rejecting all additions in round eight, accounting for most of
the runtime gap between these two searches.

\begin{table}[t]
\caption{Median B8 Train selection time (seconds). Global uses conflict
orientations (Orient.) or all permutations (Full).}
\label{tab:matched}
\centering\footnotesize
\begin{tabular*}{\columnwidth}{@{\extracolsep{\fill}}lrrrr@{}}
\toprule
Dataset & Nominal & PESS & Orient. & Full\\
\midrule
Census13 & 29.526 & 24.286 & 30.961 & 477.439\\
Forest10 & 15.392 & 5.695 & 10.449 & 10.832\\
DMV11 & 19.377 & 9.910 & 13.226 & 14.442\\
Power7 & 5.938 & 2.392 & 3.399 & 3.369\\
\bottomrule
\end{tabular*}
\end{table}

\paragraph{Separating the two sources of cost.}
We score fixed synthetic sets to hold search depth constant.
Each case uses 3,360 unit-weight tasks divided evenly among
eligibility groups. We reuse the grouped scorers and clamp-aware
loss with seeded synthetic log inputs. Table~\ref{tab:structure-cost}
reports three-run medians after warmup on one Xeon Platinum 8573C
thread. Both scorers test edge subsets to enumerate local maximal matchings. Global
also replays each orientation across groups.

\begin{table}[t]
\caption{Median scoring time per fixed set (ms). $A$ counts
acyclic orientations and $L$ sums maximal matching counts over
eligible groups. Blocks vary global conflicts (top) and local
eligibility (bottom).}
\label{tab:structure-cost}
\centering\footnotesize
\begin{tabular*}{\columnwidth}{@{\extracolsep{\fill}}rrrrrrr@{}}
\toprule
$k$ & $c$ & $d$ & $A$ & $L$ & Global & PESS\\
\midrule
8 & 7 & 2 & 128 & 35 & 9.74 & 6.66\\
8 & 10 & 2 & 384 & 38 & 20.14 & 4.42\\
8 & 17 & 2 & 2,880 & 45 & 116.94 & 3.70\\
8 & 22 & 2 & 10,080 & 50 & 408.02 & 5.00\\
8 & 28 & 2 & 40,320 & 56 & 1,556.11 & 5.65\\
\midrule
12 & 12 & 2 & 4,094 & 24 & 145.08 & 5.82\\
12 & 12 & 4 & 4,094 & 36 & 156.73 & 7.20\\
12 & 12 & 6 & 4,094 & 60 & 179.09 & 9.74\\
12 & 12 & 8 & 4,094 & 108 & 205.50 & 11.93\\
12 & 12 & 10 & 4,094 & 192 & 226.41 & 25.10\\
\bottomrule
\end{tabular*}
\end{table}

\paragraph{Global conflicts at $d=2$.}
Eight objects form a star of $h$ edges with a path of $8-h$
edges attached to one leaf. We prescribe all 28 pairs of objects
as distinct eligibility groups in the abstract matching model.
The conflict graph is a clique with a tail, giving
$h!\,2^{8-h}$ orientations. As $h$ grows from two to eight,
the count rises from 128 to 40,320. Global goes from 9.74 ms
to 1.56 s while PESS stays below 7 ms. Even two eligible
objects per task can induce a large shared-order search.

\begin{table*}[t]
\caption{Indexed Census13 Test (10,000 occurrences per arm).
The bitmap hook is enabled during planning and disabled during
fixed-plan repricing. Can.\ and Rev.\ denote canonical and reverse priority.}
\label{tab:downstream}
\centering\footnotesize
\setlength{\tabcolsep}{3pt}
\begin{tabular*}{\textwidth}{@{\extracolsep{\fill}}lrrrrrrr@{}}
\toprule
 & & \multicolumn{2}{c}{Nominal B8} & \multicolumn{2}{c}{PESS B8} & \multicolumn{2}{c}{Global B8}\\
\cmidrule(lr){3-4}\cmidrule(lr){5-6}\cmidrule(l){7-8}
Metric & NoExt & Can. & Rev. & Can. & Rev. & Can. & Rev.\\
\midrule
MALE & 0.7913 & \textbf{0.4664} & 0.5268 & 0.5002 & 0.5002 & 0.5000 & 0.5004\\
Q-error P95 & 18.50 & \textbf{6.00} & 7.94 & 6.50 & 6.50 & 6.49 & 6.50\\
Mean TCPC & 815.92 & \textbf{795.26} & 797.51 & 796.75 & 796.75 & 796.75 & 796.75\\
Cost reduction (\%) & -- & \textbf{2.53} & 2.26 & 2.35 & 2.35 & 2.35 & 2.35\\
\midrule
Changed plans vs. B0 & -- & 1,452 & 1,442 & 1,159 & 1,159 & 1,155 & 1,155\\
Lower TCPC vs. B0 & -- & \textbf{1,220} & 1,156 & 1,019 & 1,019 & 1,019 & 1,019\\
Equal TCPC vs. B0 & -- & 8,548 & 8,558 & 8,844 & 8,844 & 8,845 & 8,845\\
Higher TCPC vs. B0 & -- & 232 & 286 & 137 & 137 & \textbf{136} & \textbf{136}\\
Improved$^\ast$ (\%) & -- & 84.02 & 80.17 & 87.92 & 87.92 & \textbf{88.23} & \textbf{88.23}\\
\bottomrule
\end{tabular*}
\par\smallskip
\parbox{\textwidth}{\footnotesize $^\ast$Fraction of plan-changing
occurrences with lower TCPC relative to NoExt B0.}
\end{table*}

\paragraph{Local eligibility at $c=12$.}
We fix a cycle of twelve objects and use its twelve cyclic
windows of $d$ consecutive objects as eligibility groups.
Every instance has $2^{12}-2$ acyclic orientations. As $d$
grows from two to ten, the total number of local matchings
rises from 24 to 192. PESS time grows from 5.82 to 25.10 ms.
Global also incurs more local work, rising from 145 to 226 ms
at a fixed orientation count. Both scorers pay for local enumeration.
Global also pays for the orientations induced by shared conflicts.

\subsection{Downstream impact on query plans}

\label{sec:downstream}
We add 13 single-column B-tree indexes to Census13 and retain
the frozen B8 sets of Nominal, Global and PESS (eight, seven
and six objects). For BitmapAnd, PostgreSQL multiplies child
selectivities. Our bitmap costing hook uses applicable MCVs
on the combined predicates to estimate heap fetches. Relative
to NoExt, canonical Nominal changes 4,597 root estimates under
either rule, but changes one plan under native costing and
1,452 with the hook enabled.

We paired 70,000 observations by query occurrence across seven
configurations, matching data, samples, ordinary statistics,
index definitions, PostgreSQL source and cost settings. After
verifying index definitions we normalized local index OIDs.
TCPC measures the model cost of the chosen plan, recomputed
with certified predicate counts and no re-optimization.

Canonical Nominal yields the lowest mean TCPC (795.26,
Table~\ref{tab:downstream}). Its changed plans cost 16.23\% less
in aggregate than their NoExt counterparts, though Q-error
improves and TCPC rises in 181 cases. Reversing Nominal changes
1,750 root estimates and 226 plans. TCPC rises in 165 cases
and falls in 61, increasing 0.282\% overall (maximum paired
ratio 3.059).

Both Global orders yield the fewest cost increases relative to
NoExt (136) and the highest improvement rate among changed
plans (1,019 of 1,155, or 88.23\%). Global adds one object on
\texttt{capital\_loss} and \texttt{sex} to the PESS set. Compared
with PESS, Global changes 345 row estimates under canonical
priority and 841 under reverse priority. Under each priority,
four plans differ and only one TCPC changes, falling from
47.33 to 32.57. Reversing priority changes 496 row estimates
for Global and none for PESS, preserving all plans and costs
within each set.

\section{Related Work}

\paragraph{Statistics selection.}
Chaudhuri and Narasayya seek a small set of statistics that
preserves plan quality~\cite{chaudhuri2000stats}. SIT uses plan
cost sensitivity to select statistics on intermediate tables
\cite{bruno2002sit}. CORDS discovers correlations and soft
dependencies from samples~\cite{ilyas2004cords}. Query feedback
can reveal dependencies~\cite{haas2007dependencies} or guide
changes to histogram attributes and memory allocations, as in
SASH~\cite{lim2003sash}. SAP HANA's Statisticum manages
statistics requests~\cite{nica2017statisticum}.
StatAdvisor selects groups of statistical
views that jointly change a plan, charging once for a view shared
across groups~\cite{elhelw2009statadvisor}. A shared priority couples queries
in another way. Two queries may attain their
largest losses only under opposite priorities for the same pair
of objects. Global maximizes their aggregate loss over feasible orders.

\paragraph{Statistics exploitation.}
SIT favors rewrites that rely on fewer independence assumptions
\cite{bruno2002sit}. Teradata combines nonoverlapping statistics
to estimate distinct counts~\cite{teradatademographics}.
Conditional selectivity and maximum entropy exploit information
from overlapping summaries~\cite{bruno2004conditional,markl2005entropy,
markl2007entropy}. Tzoumas et al.\ factor a joint distribution
into low-dimensional components~\cite{tzoumas2013graphical}.
Chen et al.\ represent alternative estimates as paths in a
cardinality estimation graph and study the accuracy of path choices
\cite{chen2022ceg}. In our PostgreSQL setting, each query restricts a single
deployment priority to its eligible MCVs~\cite{pg16stats,pg1614source}.

\paragraph{Robust database design.}
El Gebaly and Aboulnaga study how physical designs withstand
cost estimation errors and workload changes~\cite{elgebaly2008robust}.
PARQO evaluates plans under cardinality uncertainty
\cite{xiu2024parqo}. In ESS the workload is fixed during scoring.
The selected objects determine which priority comparisons can
affect estimates, a form of decision-dependent uncertainty
\cite{nohadani2018decision}. Allowing each query its own worst
priority yields the PESS upper bound, analogous to rectangular
uncertainty in robust dynamic programming~\cite{iyengar2005robust}.

\paragraph{Priority orders and conflict graphs.}
A maximal matching covers or blocks every eligible edge, linking
local exploitation to edge domination~\cite{yannakakis1980edge}.
Weighted greedy matching studies how tie choices affect the
weight of a matching~\cite{deligkas2017weighted}. Global evaluates
one order across many eligibility graphs. We draw on the
correspondence between update orders modulo noninteracting swaps
and acyclic orientations~\cite{macauley2009cycle}, and on algorithms
for listing these orientations~\cite{squire1998orientations}.
Each query retains only its eligible objects, so a representative
order must preserve the relevant comparisons on every such graph.

\paragraph{Learned cardinality estimation.}
Query-driven models such as MSCN and lightweight range estimators
learn from query features and observed cardinalities
\cite{kipf2019mscn,dutt2019lightweight}. AutoCE uses workload
characteristics to recommend a learned estimator~\cite{zhang2023autoce}.
Naru and NeuroCard learn
autoregressive distributions over data~\cite{yang2019naru,yang2020neurocard}.
DeepDB structures a joint distribution as a relational sum-product
network. Product nodes factor disjoint variable groups and sum
nodes represent mixtures~\cite{hilprecht2020deepdb}.

Other estimators choose how to combine local distributions at
query time. CoDe learns overlapping blocks by tensor decomposition
and fuses selected blocks under conditional independence given
their shared attributes~\cite{zhu2025code}. A related histogram
approach, Metis, uses workload feedback to choose attribute sets.
During inference it favors histograms that overlap the attributes
already covered and breaks ties by construction order
\cite{huang2026metis}. In our pairwise MCV setting, consuming
an attribute excludes competing pairs. ESS asks how the advisor
should choose objects when one priority will resolve these
conflicts across the workload and the advisor does not yet
know that priority.

\section{Discussion and Conclusion}
\label{sec:limitations}
\paragraph{Findings and implications.}
With control over deployment, Joint-Greedy improves accuracy by
ordering the same objects. With a known priority, Nominal matches
or beats Global and PESS on canonical MALE. Under order variation,
Global lowers both mean and maximum observed MALE relative to
Nominal in seven of eight comparisons. Sparse conflicts make exact
Global scoring practical at these budgets. When many conflicts
span the workload but each task sees few objects, PESS can still
score tasks independently. Its conservatism can reverse the sign
of a candidate's gain even when the final bound is tight.
\paragraph{Scope and future directions.}
Our experiments use single-table conjunctions and two-column
PostgreSQL MCVs, with pilot coverage of BETWEEN. The model assumes
fixed eligibility and conflicts under one shared order. A natural
extension is partial control, where an advisor can order new
objects but must preserve the relative order of existing ones.
This restricts the risk calculation to compatible orders.
Higher-dimensional MCVs raise a different structural question:
objects with overlapping definitions may consume disjoint remaining
predicate groups by using only subsets of their keys. A dynamic
assignment of predicates to local summaries, rather than a matching
of entire objects, would then be needed. The generic objectives
apply given a justified admissible scheme family and loss; the
pairwise feasibility and scoring results do not establish such
a model. Comparing query-dependent composition with learned or
coordinated joint distributions under a common resource budget,
including marginal consistency and inference cost, remains open.

\end{document}